\documentclass[aps,pra,a4paper,10pt,reprint,twoside,superscriptaddress,
onecolumn,nofootinbib,longbibliography,noeprint,floatfix]{revtex4-2}
\usepackage{amsmath,amssymb,amsthm}
\usepackage{microtype}
\usepackage{booktabs,tabularx}
\usepackage{graphicx,xcolor}
\usepackage{tikz,pgfplots}
\usetikzlibrary{calc}
\pgfplotsset{compat=1.18}
\usepackage[unicode,colorlinks=true,linkcolor=blue,citecolor=blue,
urlcolor=blue,pdfencoding=auto]{hyperref}
\usepackage{cleveref}
\hypersetup{
  pdftitle={Cheaper Clifford+T rotation synthesis with improved catalysts},
  pdfauthor={Danial Motlagh and Utkarsh Azad},
  pdfsubject={Rotation synthesis with small reusable catalysts and expected-T lower bounds},
  pdfkeywords={rotation synthesis, T count, catalyst, mixed fallback, lower bounds}
}
\definecolor{paperblue}{HTML}{185B83}
\definecolor{paperorange}{HTML}{BE6522}
\definecolor{papergreen}{HTML}{247852}
\newtheorem{proposition}{Proposition}
\newtheorem{theorem}{Theorem}

\newcommand{\Tr}{\operatorname{Tr}}
\newcommand{\diag}{\operatorname{diag}}

\newcommand{\E}{\mathbb E}
\newcommand{\ket}[1]{|#1\rangle}
\newcommand{\bra}[1]{\langle#1|}
\newcommand{\Bthree}{\mathcal B_3}

\newcommand{\ImprovedNoCatalystFit}{0.580\log_2(1/\epsilon)-1.74}
\newcommand{\ImprovedNoCatalystLogFit}{0.534\log_2(1/\epsilon)+0.795\log_2\!\log_2(1/\epsilon)-4.212}
\newcommand{\ImprovedGammaFit}{0.327\log_2(1/\epsilon)+0.05}
\newcommand{\ImprovedGammaLogFit}{0.266\log_2(1/\epsilon)+1.059\log_2\!\log_2(1/\epsilon)-3.239}
\newcommand{\ImprovedBankFit}{0.290\log_2(1/\epsilon)+0.28}
\newcommand{\ImprovedBankLogFit}{0.212\log_2(1/\epsilon)+1.335\log_2\!\log_2(1/\epsilon)-3.860}
\newcommand{\ImprovedFiveQubitFit}{0.279\log_2(1/\epsilon)+0.34}
\newcommand{\ImprovedFiveQubitLogFit}{0.206\log_2(1/\epsilon)+1.263\log_2\!\log_2(1/\epsilon)-3.582}
\newcommand{\NativeFitRows}{%
No catalyst & 1 & \(\ImprovedNoCatalystFit\) & \(\ImprovedNoCatalystLogFit\) \\
One catalyst \(\Gamma_3\) & 2 & \(\ImprovedGammaFit\) & \(\ImprovedGammaLogFit\) \\
Three catalysts \(\Bthree\) & 4 & \(\ImprovedBankFit\) & \(\ImprovedBankLogFit\) \\
Five catalyst qubits & 6 & \(\ImprovedFiveQubitFit\) & \(\ImprovedFiveQubitLogFit\) \\
}

\begin{document}
\title{Cheaper Clifford+\texorpdfstring{\(T\)}{T} rotation synthesis with improved catalysts}
\author{Danial Motlagh}
\affiliation{Xanadu, Toronto, ON, M5G 2C8, Canada}
\author{Utkarsh Azad}
\affiliation{Xanadu, Toronto, ON, M5G 2C8, Canada}
\begin{abstract}
Single-qubit rotations are a fundamental building block of quantum
algorithms, making their efficient fault-tolerant implementation a central
task in quantum compilation. The previous state-of-the-art algorithm
for Clifford+\(T\) rotation synthesis achieves an empirical mean cost of
\(0.53\log_2(1/\epsilon)+4.86\) \(T\) gates using mixed fallback,
where \(\epsilon\) is the target error. With three catalyst qubits,
we reduce this cost to approximately \(\ImprovedBankFit\),
roughly halving the expected \(T\)-count. A single-catalyst
alternative achieves \(\ImprovedGammaFit\).
The construction combines an exact two-\(T\) implementation of a
\(\pi/3\) rotation with inexpensive irrational-angle rotations and
cancellations between repeated uses, together with optimized classical
branching in the fallback compiler. We prove that the two-\(T\)
primitive is optimal even with an arbitrary finite pure catalyst bank.
We also improve the leading coefficient of the catalyst-free
worst-case expected-\(T\) lower bound from \(1/6\) to
\(1/[2\log_2(1+\sqrt2)]\simeq0.39322\).
\end{abstract}
\maketitle

\section{Introduction}
\label{sec:intro}

Single-qubit rotations are a fundamental building block of quantum
computation. They appear in Trotterized Hamiltonian
simulation~\cite{childs2018,childs2021,casares2026theory,maxwell2026practical}, quantum state
preparation~\cite{mottonen2005,plesch2011}, and unitary
synthesis~\cite{vartiainen2004,shende2006}, where large computations are decomposed
into elementary rotations and entangling gates. In a fault-tolerant
implementation, arbitrary rotation angles must in turn be approximated
using a discrete gate set, commonly Clifford+\(T\). The relatively
high cost of \(T\) gates makes their count a central measure of
synthesis efficiency~\cite{ross2015}. Because an algorithm may require
many such rotations, reducing the cost of this elementary subroutine
directly lowers its total non-Clifford gate count.\\

Rotation synthesis has improved substantially through the use of
ancillary qubits, measurements, and classical randomness. For
target error \(\epsilon\), typical
ancilla-free synthesis costs about \(3\log_2(1/\epsilon)\) \(T\) gates~\cite{ross2015}.
Repeat-until-success constructions reduce the mean leading cost to
approximately \(1.15\log_2(1/\epsilon)\)~\cite{bocharov2015rus}, while probabilistic
fallback constructions approach \(\log_2(1/\epsilon)\)~\cite{bocharov2015fallback}.
Randomly mixing approximations suppresses their leading coherent
error, approximately halving the required
cost~\cite{hastings2017,campbell2017}.
Combining this idea with fallback circuits,
Kliuchnikov et al.~\cite{kliuchnikov2023} obtain the previous
state-of-the-art empirical mean \(T\)-count of \(0.53\log_2(1/\epsilon)+4.86\)
for mixed-fallback rotation synthesis. Their compiler provides the
starting point for our work.\\

A complementary route to cheaper synthesis is to enlarge the set of
inexpensive rotations available to the compiler. A \emph{catalyst} is
an ancillary quantum state that enables an operation while returning
unchanged, allowing the same state to be reused. Catalytic embeddings
can thereby implement rotations outside the exactly synthesizable
Clifford+\(T\) set~\cite{amy2023}. We use short catalytic circuits
as additional primitives within the mixed-fallback construction.
Our first circuit implements \(P(\pi/3)=\diag(1,e^{i\pi/3})\)
with two \(T\) gates and one catalyst qubit, halving the four-\(T\)
cost of the corresponding known catalytic
implementation~\cite{amy2023}. We then introduce two single-qubit
catalysts for irrational-angle rotations and cancel gates between
repeated uses of these primitives. We further reduce synthesis costs by optimizing classical choices
throughout the fallback circuit.\\

Using only the $\pi/3$ catalyst, our compiler gives an empirical mean cost of
\(\ImprovedGammaFit\). With all three catalysts, the cost becomes
\begin{equation}
 \widehat{\E_\theta[T]}\simeq \ImprovedBankFit.
 \label{eq:headline}
\end{equation}
Table~\ref{tab:comparison} and Fig.~\ref{fig:cost} compare these
results with previous methods. The three-catalyst construction
approximately halves the published mixed-fallback cost.
All online \(T\) gates, including failed attempts and corrections,
are counted; the catalyst states are supplied in advance.
Section~\ref{sec:results} details the numerical comparison.\\

We also derive lower bounds on adaptive rotation synthesis. Without
a catalyst, we strengthen the known worst-case expected-\(T\) lower
bound from \(\tfrac16\log_2(1/\epsilon)-O(\log_2\log_2(1/\epsilon))\)~\cite{bchk2020} to
\(\log_2(1/\epsilon)/[2\log_2(1+\sqrt2)]-O(\log_2\log_2(1/\epsilon))\). With catalysts, we obtain bounds that depend
on the supplied states and prove that two \(T\) gates are necessary
for an exact \(\pi/3\) rotation with any finite pure catalyst bank.
The bounds are summarized in Sec.~\ref{sec:results}, with their
derivations in Appendix~\ref{app:bounds}.

\section{Cheaper rotation synthesis with catalysts}
\label{sec:catalysts}
\label{sec:results}

\begin{figure}[!t]
  \centering
  \includegraphics[width=0.9\linewidth]{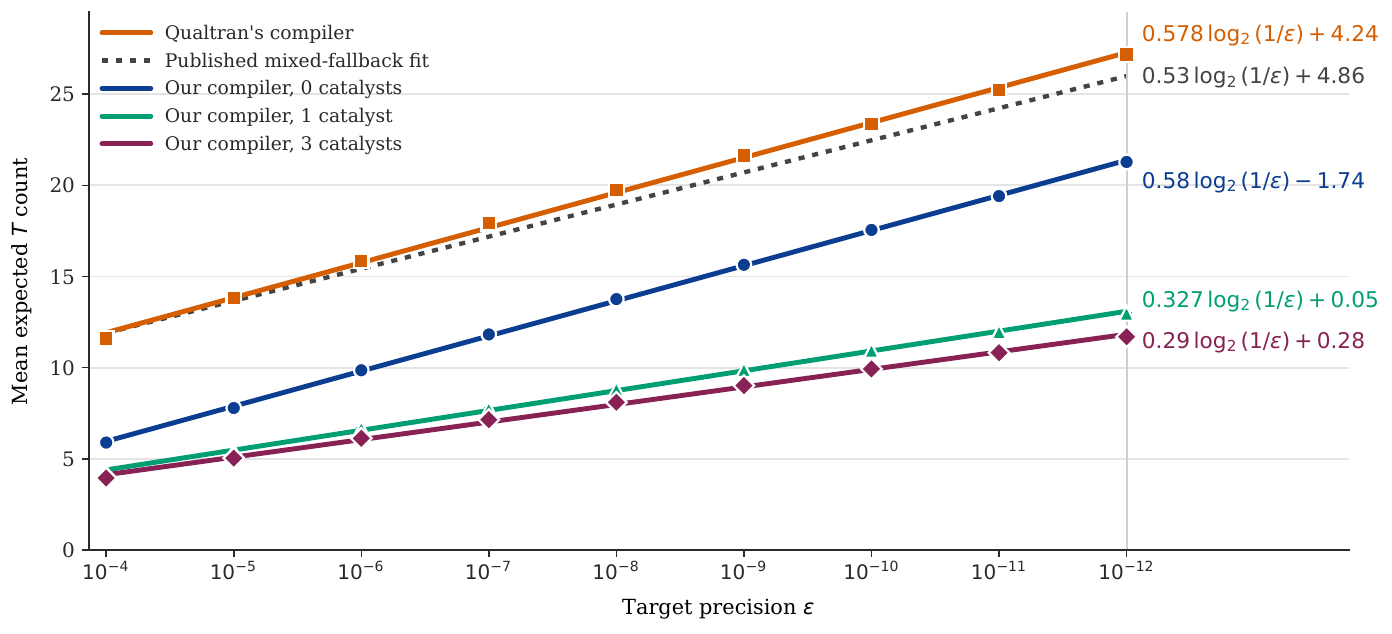}
  \caption{Comparison of mean expected \(T\)-count as a function of target precision for Qualtran's mixed-fallback
compiler~\cite{harrigan2024expressing}, the published mixed-fallback fit~\cite{kliuchnikov2023}, and our
compiler with zero, one, and three catalysts, on the same 2{,}048 random angles.
Markers are measured means; solid lines are least-squares fits over
\(10^{-12}\le\epsilon\le10^{-4}\).}
  \label{fig:cost}
\end{figure}
We augment the mixed-fallback compiler with three catalyst-enabled rotations of the form \(P(\theta) = \diag(1,e^{i\theta})
\). The first is a two T gate implementation of a $\pi/3$ rotation
\begin{figure}[h]
\centering
\begin{tikzpicture}[
 x=0.67cm,y=0.75cm,
 gate/.style={draw,fill=white,minimum width=0.64cm,minimum height=0.64cm,inner sep=3pt,text height=2ex,text depth=0.5ex},
 every node/.style={font=\fontsize{11}{13}\selectfont}]
\begin{scope}
 \draw (-0.95,0) -- (11.60,0);
 \draw (-0.95,-1.20) -- (11.60,-1.20);
 \node[anchor=east] at (-1.00,0) {$\ket{\psi}$};
 \node[anchor=west] at (11.65,0) {$P(\pi/3)\,\ket{\psi}$};
 \node[anchor=east] at (-1.00,-1.20) {$\ket{\Gamma_3}$};
 \node[anchor=west] at (11.65,-1.20) {$\ket{\Gamma_3}$};
 \draw (0,0) -- (0,-1.20);
 \fill (0,0) circle (2.1pt);
 \node[gate] at (0,-1.20) {$Y$};
 \node[gate] at (2.45,-1.20) {$T$};
 \node[gate] at (4.9,-1.20) {$H$};
 \node[gate] at (7.35,-1.20) {$T$};
 \draw (9.8,0) -- (9.8,-1.20);
 \fill (9.8,0) circle (2.1pt);
 \node[gate] at (9.8,-1.20) {$Y$};
 \node[gate] at (11,0) {$Z$};
\end{scope}
\end{tikzpicture}
\end{figure} 

\noindent complemented by two irrational-angle rotations, $\Phi_{\pm} = \arccos\left(\frac{2\pm\sqrt2\vphantom{y}}{4}\right)$, at three \(T\) gates each

\begin{figure}[h]
\centering
\begin{tikzpicture}[
 x=0.67cm,y=0.75cm,
 gate/.style={draw,fill=white,minimum width=0.64cm,minimum height=0.64cm,inner sep=3pt,text height=2ex,text depth=0.5ex},
 every node/.style={font=\fontsize{11}{13}\selectfont}]
\begin{scope}
 \draw (-0.95,0) -- (11.60,0);
 \draw (-0.95,-1.20) -- (11.60,-1.20);
 \node[anchor=east] at (-1.00,0) {$\ket{\psi}$};
 \node[anchor=west] at (11.65,0) {$P\!\left(\Phi_{\pm}\right)\,\ket{\psi}$};
 \node[anchor=east] at (-1.00,-1.20) {$\ket{B_\pm}$};
 \node[anchor=west] at (11.65,-1.20) {$\ket{B_\pm}$};
 \draw (0,0) -- (0,-1.20);
 \fill (0,0) circle (2.1pt);
 \node[gate] at (0,-1.20) {$Y$};
 \node[gate] at (1.4,-1.20) {$T$};
 \node[gate] at (2.8,-1.20) {$H$};
 \node[gate] at (4.2,-1.20) {$S$};
 \node[gate] at (5.6,-1.20) {$T^{\pm1}$};
 \node[gate] at (7,-1.20) {$H$};
 \node[gate] at (8.4,-1.20) {$T$};
 \draw (9.8,0) -- (9.8,-1.20);
 \fill (9.8,0) circle (2.1pt);
 \node[gate] at (9.8,-1.20) {$Y$};
 \node[gate] at (11,0) {$Z$};
\end{scope}
\end{tikzpicture}
\label{fig:circuits}
\end{figure}

\noindent The normalized catalyst states are
\[
\begin{aligned}
 \ket{\Gamma_3}
 &=\sqrt{\frac{\sqrt3+1}{2\sqrt3}}\ket0
   +\sqrt{\frac{\sqrt3-1}{2\sqrt3}}\ket1,\\[0.5em]
 \ket{B_\pm}
 &=\sqrt{\frac{r_\pm-1}{2r_\pm}}\ket0
   -\sqrt{\frac{r_\pm+1}{2r_\pm}}\ket1,
 \qquad r_\pm=\sqrt{7\pm4\sqrt2}.
\end{aligned}
\]

All three circuits use the same phase-kickback construction. Let \(\ket c\) be a real eigenstate of a
single-qubit circuit \(U\), with eigenvalue \(\lambda\), so that
\(Y\ket c\) is its orthogonal eigenstate with eigenvalue \(\lambda'\).
Two controlled-\(Y\) gates select and restore the catalyst eigenstate;
adding \(Z\) on the data gives
\begin{equation}
 W_U=Z_d\,CY_{d,c}\,(I_d\otimes U_c)\,CY_{d,c},\qquad
 W_U(\ket\psi\otimes\ket c)
 =\lambda P(\theta)\ket\psi\otimes\ket c,
 \label{eq:shared}
\end{equation}
where \(e^{i\theta}=-\lambda'/\lambda\).
Only \(U\) contributes to the \(T\)-count: both \(Z\) and
\(CY=(I\otimes S)\mathrm{CNOT}(I\otimes S^\dagger)\) are Clifford.\\


For \(\Gamma_3\), the resulting two-\(T\) circuit implements \(P(\pi/3)\).
This halves the four-\(T\) cost of the equivalent order-three
phase construction in Ref.~\cite[Sec.~VI.B]{amy2023}.
Two \(T\) gates are also necessary, even with an arbitrary finite
pure catalyst bank and adaptive measurements
(Proposition~\ref{prop:twoT} in Appendix~\ref{app:bounds}).\\

Furthermore, since \(P(\pi/3)P(-\pi/4) = P(\pi/12)\) and \(P(-\pi/3)P(\pi/2) = P(\pi/6)\), \(\Gamma_3\) allows us to implement \(P(k\pi/12)\) for \(k=0,\ldots,5\) using \((0,3,2,1,2,3)\) \(T\) gates respectively. For the irrational angles, $\Phi_{\pm} = \arccos\left(\frac{2\pm\sqrt2\vphantom{y}}{4}\right)$, repeated rotations of the form \(P(k\,\Phi_\pm)\) can be implemented using \(|k|+2\) \(T\) gates instead of \(3|k|\) by fusing the adjacent cores: the outer controlled-\(Y\) pair collapses and
neighboring endpoint \(T\) gates become \(S\). The compiler searches using these reduced costs,
so the benefit of the catalysts extends beyond their individual
rotation primitives.\\

\begin{table}[!t]
\centering
\small
\renewcommand{\arraystretch}{1.2}
\setlength{\tabcolsep}{10pt}
\begin{tabular}{@{}lccc@{}}
\toprule
 & & \multicolumn{2}{c@{}}{Expected \(T\)-count}\\
\cmidrule(l){3-4}
Published protocol & Ancilla qubits & Two-parameter fit & Three-parameter fit\\
\midrule
Unitary diagonal~\cite{ross2015} & 0 & \(3.02\log_2(1/\epsilon)+1.77\) & \textemdash\\
Mixed diagonal~\cite{hastings2017,campbell2017} & 0 & \(1.52\log_2(1/\epsilon)-0.01\) & \textemdash\\
Fallback~\cite{bocharov2015fallback} & 1 & \(1.03\log_2(1/\epsilon)+5.75\) & \textemdash\\
Mixed fallback~\cite{kliuchnikov2023} & 1 & \(0.53\log_2(1/\epsilon)+4.86\) & \textemdash\\
\midrule
This work & Ancilla qubits & Two-parameter fit & Three-parameter fit\\
\midrule
\NativeFitRows
\bottomrule
\end{tabular}
\caption{Mean expected \(T\)-counts for rotation synthesis.
The published fits are reproduced from Table~1 of
Ref.~\cite{kliuchnikov2023}. Our fits come from 2,048 randomly chosen angles at $9$ different accuracies \(10^{-12}\le\epsilon\le10^{-4}\) as shown in \Cref{fig:cost}.
Ancilla counts include scratch and catalyst qubits. The five-qubit bank adds the entangled catalyst of Appendix~\ref{app:five-qubit}
to \(\Bthree\).}
\label{tab:comparison}
\end{table}

Our compiler balances the cost of the first attempt against its failure probability and continuation cost, then optimizes classical branch probabilities at successive levels of the fallback circuit. We pool candidate circuits for the same target and use their mixing probabilities as variables. Expected cost and channel coherence are linear in these variables. We use a linear program to minimize expected cost subject to a conservative error bound on the full channel, allowing residual over- and under-rotations from different failure branches to cancel to first order. We recursively compile promising failure corrections at several error tolerances, admitting higher failure probabilities when the corrections are inexpensive. A candidate can defer a data rotation until success or accumulate the target phase over up to three successful measurements, with a separate correction wherever the sequence fails. This optimization includes choices made after failed attempts and requires no additional quantum workspace.\\

We use the mixed-fallback construction of Ref.~\cite{kliuchnikov2023},
with our catalytic rotations and the improved classical compilation
procedure above. The error tolerance \(\epsilon\) is measured in the full
diamond norm. The three-catalyst bank \(\Bthree=\Gamma_3\otimes B_-\otimes B_+\) achieves the
empirical mean cost \(\ImprovedBankFit\), approximately
halving the previous \(0.53\log_2(1/\epsilon)+4.86\) benchmark.
With only \(\Gamma_3\), the cost is \(\ImprovedGammaFit\),
using two ancillas instead of four. \Cref{tab:comparison} and
\Cref{fig:cost} compare these results with the published
mixed-fallback benchmark~\cite{kliuchnikov2023}. \Cref{fig:cost} further provides a comparison of our improved compilation without any catalysts against Qualtran's existing mixed-fallback compiler~\cite{harrigan2024expressing}.\\

All variants are evaluated retrospectively on the same 2,048 random
angles at nine tolerances. In \Cref{fig:cost}, markers show the
measured means and solid lines show least-squares fits in
\(\log_2(1/\epsilon)\). The fitted slopes summarize the tested
precision range and do not establish asymptotic leading constants.
Complete adaptive channels, including failed attempts and corrections,
are checked by interval certification and independent replay.\\

In addition to a cheaper synthesis construction, we also strengthen
the lower bounds on the expected \(T\)-count for rotation synthesis.
Without catalysts, we improve the prior worst-target leading
coefficient from \(1/6\)~\cite{bchk2020} to
\(1/[2\log_2(1+\sqrt2)]\simeq0.39322\) (a factor of \(2.36\)),
and we derive a new angle-average lower-bound coefficient
\(0.19661\) that did not previously exist.
For catalytic protocols we likewise obtain bank-dependent lower
bounds: worst-target and angle-average leading coefficients
\(w\simeq0.19661\) and \(a\simeq0.09830\) for any fixed pure
one-qubit catalyst, and \(w\simeq0.04915\) and \(a\simeq0.02458\)
for any fixed pure three-qubit catalyst bank.
Separately, every exact \(P(\pi/3)\) requires at least two \(T\)
gates for an arbitrary finite pure catalyst bank returned exactly,
so the \(\Gamma_3\) primitive is optimal. 
These lower bounds concern expected cost over circuit execution
and therefore have a different quantifier from the mean empirical
fits; the gap between the catalytic lower bounds and achievable
synthesis costs remains open. Table~\ref{tab:bounds} summarizes these coefficients;
Appendix~\ref{app:bounds} gives the assumptions and proofs.\\

\section{Conclusion}

Efficient rotation synthesis is essential to reducing the cost of
fault-tolerant quantum algorithms. We have shown that small reusable
catalysts can substantially reduce the expected \(T\)-count of this
subroutine within the mixed-fallback framework. A two-\(T\)
\(\pi/3\) rotation, supplemented by two inexpensive irrational-angle
rotations, gate cancellations, and optimized classical branching,
yields an empirical mean cost of \(\ImprovedBankFit\) with three catalyst
qubits. This approximately halves the previous mixed-fallback cost.
A single-catalyst alternative achieves
\(\ImprovedGammaFit\), offering a smaller ancilla requirement.\\

Our lower bounds complement these constructions: without catalysts,
the leading coefficient of the worst-case expected-\(T\) bound
improves from \(1/6\) to \(1/[2\log_2(1+\sqrt2)]\simeq0.39322\),
and the two-\(T\) implementation of \(P(\pi/3)\) is optimal even
with an arbitrary finite pure catalyst bank. Tightening the remaining
gap between catalytic constructions and lower bounds is a natural
next step. Another is to optimize Clifford counts, circuit depth,
and measurement latency alongside \(T\)-count, while incorporating
the cost of preparing and maintaining the catalysts. These extensions
will determine how the synthesis savings translate into the total
resources of a fault-tolerant computation.

\begin{table}[!t]
\centering
\small
\renewcommand{\arraystretch}{1.15}
\setlength{\tabcolsep}{12pt}
\begin{tabular}{@{}lcc@{}}
\toprule
Resource and result & Worst target \(w\) & Angle average \(a\)\\
\midrule
No catalyst, prior bound~\cite{bchk2020} & \(1/6\simeq0.16667\) & ---\\
No catalyst, this work & \(0.39322\) & \(0.19661\)\\
Any fixed pure one-qubit catalyst bank & \(0.19661\) & \(0.09830\)\\
Any fixed pure three-qubit catalyst bank & \(0.04915\) & \(0.02458\)\\
Any fixed pure \(m\)-qubit catalyst bank
  & \((2^{m+1}\,\log_2(1+\sqrt{2}))^{-1}\)
  & \((2^{m+2}\,\log_2(1+\sqrt{2}))^{-1}\) \\
\bottomrule
\end{tabular}
\caption{Leading lower-bound coefficients for expected \(T\)-count.
The worst-target bound is \(w\log_2(1/\epsilon)-O(\log_2\log_2(1/\epsilon))\); the uniform
angle-average bound is \(a\log_2(1/\epsilon)-O(1)\).
Decimal entries are rounded.
Protocols may use adaptive measurements and unrestricted
stabilizer workspace. Catalysts are fixed independently of
the target angle and precision and return exactly.
The prior coefficient follows by optimizing the parameter in
Ref.~\cite[Theorem~5.2]{bchk2020}; a dash denotes no
angle-average comparison from that theorem.}
\label{tab:bounds}
\end{table}


\bibliography{bib}

\appendix

\section{An entangled two-qubit catalyst}
\label{app:five-qubit}

One entangled catalyst \(\ket{C_7}_{ab}\) adds the exact rotation
\(P(\theta_7)\), where \(\theta_7=\arctan(1/\sqrt7)\), to the rotations
available from \(\Bthree\). The bank \(\mathcal B_5=\Bthree\otimes C_7\)
contains four catalyst states on five qubits. The normalized state of the pair is
\[
\begin{aligned}
 \ket{C_7}_{ab}
 &=\frac{\ket{u_+}_a\ket0_b+e^{i\varphi}\ket{u_-}_a\ket1_b}{\sqrt2},
 &\qquad \varphi&=\tfrac12\arccos\!\left(-\frac{4+\sqrt7}{9}\right),\\
 \ket{u_\pm}
 &=\frac{(\sqrt7-1)\ket0+(\pm2-i\sqrt2)\ket1}{\sqrt{14-2\sqrt7}} .
\end{aligned}
\]

\begin{figure}[!ht]
\centering
\usetikzlibrary{decorations.pathreplacing}
\begin{tikzpicture}[
  x=0.72cm,y=0.83cm,
  gate/.style={draw,fill=white,minimum width=0.64cm,minimum height=0.64cm,
    inner sep=3pt,text height=2ex,text depth=0.5ex},
  every node/.style={font=\fontsize{11}{13}\selectfont}]
\newcommand{\CsevenCX}[3]{%
  \draw (#1,#2)--(#1,#3);
  \fill (#1,#2) circle (2.1pt);
  \draw[fill=white] (#1,#3) circle (4.3pt);
  \draw ([xshift=-4.3pt]#1,#3)--([xshift=4.3pt]#1,#3);
  \draw ([yshift=-4.3pt]#1,#3)--([yshift=4.3pt]#1,#3);}
\newcommand{\CsevenCZ}[3]{%
  \draw (#1,#2)--(#1,#3);
  \fill (#1,#2) circle (2.1pt);
  \fill (#1,#3) circle (2.1pt);}
\newcommand{\CsevenGate}[3]{\node[gate] at (#1,#2) {$#3$};}
\foreach \row in {0,-1,-2} {\draw (-0.65,\row)--(12.16,\row);}
\node[anchor=east] at (-0.70,0) {$\ket{\psi}$};
\node[anchor=west] at (12.21,0) {$P(\theta_7)\,\ket{\psi}$};
\draw[decorate,decoration={brace,mirror,amplitude=3.6pt}]
  (-0.76,-0.88)--(-0.76,-2.12);
\draw[decorate,decoration={brace,amplitude=3.6pt}]
  (12.27,-0.88)--(12.27,-2.12);
\node[anchor=east] at (-0.96,-1.50) {$\ket{C_7}$};
\node[anchor=west] at (12.47,-1.50) {$\ket{C_7}$};
\CsevenCX{0}{0}{-1}
\CsevenCZ{1.15}{0}{-2}
\CsevenGate{2.30}{-1}{S}
\CsevenGate{2.30}{-2}{X}
\CsevenGate{3.45}{-1}{T}
\CsevenCX{4.60}{-2}{-1}
\CsevenGate{5.75}{-1}{H}
\CsevenGate{6.90}{-1}{T}
\CsevenGate{8.05}{-1}{H}
\CsevenCX{9.20}{0}{-1}
\CsevenGate{10.35}{-1}{T^\dagger}
\CsevenCX{11.50}{0}{-1}
\end{tikzpicture}
\caption{A three-\(T\) implementation of \(P(\arctan(1/\sqrt7))\).
The lower wires carry qubits \(a,b\) of the joint catalyst.}
\label{fig:catalyst-c7}
\end{figure}
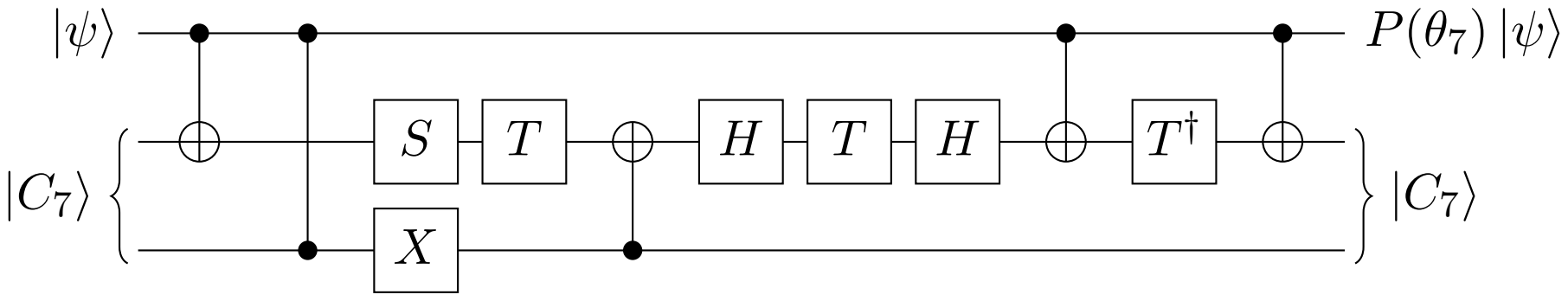

For data inputs \(\ket0\) and \(\ket1\), the circuit in
Fig.~\ref{fig:catalyst-c7} returns \(\ket{C_7}\) with phases
\(e^{i(3\pi/8-\theta_7/2)}\) and \(e^{i(3\pi/8+\theta_7/2)}\),
respectively. Their ratio gives the desired relative phase \(e^{i\theta_7}\).
Between copies, the adjoining data-controlled \(X_a\) gates cancel.
The last \(T_a^\dagger\) then commutes through \(CZ_{d,b}\), \(S_a\),
and \(X_b\) and cancels the next \(T_a\). Each further copy therefore
adds one \(T\) gate. Using the adjoint for negative powers gives
\(P(k\theta_7)\) at a cost of \(|k|+2\) \(T\) gates for every nonzero integer \(k\).\\

At \(\epsilon=10^{-12}\), the added pair lowers the mean expected count
from \(11.694\) to \(11.352\) \(T\) gates per rotation, a \(2.93\%\) reduction.
On a second set of 2,048 angles at the same nine precisions, the linear
and three-parameter fits for \(\mathcal B_5\) in Table~\ref{tab:comparison}
have root-mean-square prediction errors of \(0.101\) and \(0.019\) \(T\) gates,
respectively.

\section{Lower bounds and optimality}\label{app:bounds}

Let \(c_B(\theta,\epsilon)\) be the infimum of the expected \(T,T^\dagger\)
count over adaptive implementations of \(P(\theta)=\operatorname{diag}(1,e^{i\theta})\)
within full diamond error \(\epsilon\) and over all physical inputs, including
those entangled with a reference. Stabilizer ancillas and circuit depth are unrestricted.
The protocol terminates almost surely and returns its only supplied nonstabilizer
resource, a finite pure bank \(B\), exactly and uncorrelated on every terminal
history for every input. With continuous classical labels, history statements
hold almost surely. Write \(L=\log_2(1/\epsilon)\), \(u=1+\sqrt2\) and
\(d\mu=d\theta/(2\pi)\).\\

\begin{theorem}\label{thm:lowerbounds}
Let \(B\) be any joint pure state of \(m\) catalyst qubits, fixed independently
of \(\theta\) and \(\epsilon\). Suppose the protocol returns \(B\)
exactly on every terminal branch for every input. With \(s=2^{m+1}\),
\[
 \sup_\theta c_B(\theta,\epsilon)\ge\frac{L-O(\log L)}{s\log_2u},
 \qquad \int c_B(\theta,\epsilon)\,d\mu\ge\frac{L}{2s\log_2u}-O(1).
\]
For \(m=0,1,3\) the coefficient pairs round to
\((0.39322,0.19661)\), \((0.19661,0.09830)\), and \((0.04915,0.02458)\),
respectively.
\end{theorem}

\begin{proof}
{\it Population gap.} For a pure qubit prepared at cost \(t\) by postselection
returning \(B\), every nonzero Pauli population is at least
\(g_t=(1+C\lambda^t)^{-1}\) for fixed \(C\ge1\), \(\lambda=u^s\).
Diagonalize the bank's stabilizers and remove their product factors, leaving dimension
\(R\le 2^m\). Put \(c=\cos(\pi/8)\),
\(\ket H=c\ket0+\sin(\pi/8)\ket1\), and \(D_t=(\sqrt2)^{3t}\).
Inject one \(\ket H\) per gate on the branch.
Stabilizer nullity (qubit count minus the number of independent Pauli
stabilizers) adds on products by Pauli factorization. Its monotonicity
under stabilizer postselection~\cite[Theorem~5.3]{bchk2020} leaves only
stabilizer outputs at \(t=0\), which satisfy the bound at every cost.

Otherwise the same normal form converts \(B\otimes H^{\otimes t}\) to
\(B\otimes\psi\otimes S\) by \(t-1\) commuting Pauli projections followed
by a Clifford \(U\). Their conjugated generators stabilize only the \(t-1\)
qubits of the stabilizer state \(S\), hence generate its full stabilizer.
In the desired Pauli basis put
\(M_j=(I\otimes\bra{j,S})U(I\otimes\ket H^{\otimes t})\).
Then \(M_j\ket B=\alpha_j\ket B\), with populations proportional to
\(p_j=|\alpha_j|^2\). For the Pauli matrix \(A_j\) of \(X\mapsto M_jXM_j^\dagger\),
\(D_t A_j\in\operatorname{Mat}(\mathbb Z[\sqrt2])\) because
the adjoint inserts \(\ket{j,S}\bra{j,S}\) of denominator \(2^t\),
and each resource Pauli expectation belongs to \(\{0,1,\pm1/\sqrt2\}\).
Each row's squared norm is the overlap of \(H^{\otimes t}\) with the resource
marginal of \(U^\dagger\ket{a,j,S}\), a stabilizer mixture. Stabilizer-fidelity
multiplicativity~\cite[Theorem~5 and Corollary~3]{bravyi2019} bounds it by \(c^{2t}\).
Summing the row norms squared gives \(\|M_j\|^2\le\beta=Rc^{2t}\).
Under entrywise conjugation \((a+b\sqrt2)^\bullet=a-b\sqrt2\) for \(a,b\in\mathbb Q\),
\(\rho_H^\bullet=Y\rho_HY\), so \(A_j^\bullet\) also has spectral radius at most \(\beta\).

For \(p_0>0\), let \(\eta_1=\alpha_0,\ldots,\eta_e\) be the nonzero
eigenvalues of \(M_0\), with multiplicity. The lowest-degree nonzero term
of \(\det(xI-A_0)\), \(A_0\sim\overline M_0\otimes M_0\), has coefficient
\(\pm b\) with \(b=(\prod_i|\eta_i|^2)^e\). Thus \(D_t^{e^2}b\) is integral
and \(|b^\bullet|\le\beta^{e^2}\). Its quadratic norm gives
\[
 1\le D_t^{2e^2}|bb^\bullet|
 \le D_t^{2e^2}(p_0\beta^{e-1})^e\beta^{e^2},
 \qquad p_1/p_0\le(D_t\beta)^{2e}\le(Ru^t)^s .
\]
This gives \(g_t\) with \(C=R^s\).

{\it Worst target.} Test \(\ket\pm\), correcting the minus output by \(Z\) to target
\(v_\theta=P(\theta)\ket+\). Refine discards in a stabilizer basis.
The target projector bounds each test's mean
\(D(v,v_\theta)^2=1-|\langle v|v_\theta\rangle|^2\) by \(\epsilon/2\).
Every event effect \(E\) satisfies
\(\Tr(\rho E)\le\Tr E=\Pr_+(E)+\Pr_-(E)\). Thus a squared-distance
floor \(h>0\) for cost \(\le k\) gives \(\Pr_\rho(T\le k)\le\epsilon/h\).
Choose \(\theta=\arcsin\sqrt{g_k}\). After a Hadamard the target's
population angle \(\arcsin\sqrt q\) is \(\theta/2\); feasible angles are zero or at least
\(\theta\). Aligning phases gives \(h=\sin^2(\theta/2)\ge g_k/4\).
For \(k=\lfloor(L-\log_2 L)/\log_2\lambda\rfloor\),
\(\E_\rho T\ge(k+1)(1-4\epsilon/g_k)\), proving the first bound.

{\it Angle average.} Prepare distinct cost-\(\le k\) rays \(v,w\) successively.
Their singlet weight is \(p=D(v,w)^2/2\), and another Bell state has
weight \(b'\ge(1-p)/3\). Bell decoding and affine relabelling send
these to \(01,00\). Postselecting the first bit to zero gives population
\(p/(p+b')\ge g_{2k}\). Hence \(D(v,w)\ge\delta_k=
\sqrt{2/(1+3C\lambda^{2k})}\). Compactness makes the catalogue finite.
Write \(h_k(\theta)\) for its squared distance to \(v_\theta\).
Each radius-\(r\) ball meeting the equator cuts an arc of length \(O(r)\),
since \(D(v_\theta,v_\phi)=|\sin((\theta-\phi)/2)|\).
For \(r\le\delta_k/4\), one point per arc gives \(\delta_k/2\)-separation,
so \(\mu\{h_k\le r^2\}=O(r/\delta_k)\), trivially also for larger \(r\).
Integrating the pointwise cheap-event bound (\(\epsilon/0=\infty\)) gives
\[
 \int\min(1,\epsilon/h_k)\,d\mu
 =\int_0^1\mu\{h_k\le\epsilon/x\}\,dx
 =O(\sqrt\epsilon\,\lambda^k).
\]
Every expected cost dominates the sum of \(1-\min(1,\epsilon/h_k)\)
over \(0\le k<L/(2\log_2\lambda)\). The geometric errors sum to \(O(1)\),
also for lower integrals.
\end{proof}

For the prior Table~II entry, Beverland et al.~\cite[Theorem~5.2]{bchk2020}
give \(\E T\ge(1-1/A)((L-\log_2 A)/6-1)\) for \(A>1\),
\(\epsilon<(2^8A)^{-1}\), and suitable off-diagonal population.
\(H P(\theta)H\) realizes every such population at the same cost as
\(P(\theta)\). Taking \(A=L\) yields \(L/6-O(\log L)\).

\setcounter{proposition}{2}
\begin{proposition}\label{prop:twoT}
Every exact \(P(\pi/3)\) uses at least two charged \(T\) gates on every
nonzero terminal history, for any exactly returned finite pure bank.
The \(\Gamma_3\) circuit attains two.
\end{proposition}
\begin{proof}
Both corrected tests give \(v=P(\pi/3)\ket+\) on every nonzero branch.
Nullity excludes \(t=0\); at \(t=1\) equality makes \(B\otimes H\) and
\(B\otimes v\) Clifford equivalent up to stabilizer factors. The moment
\(Q(\psi)=2^{-n}\sum_{P\in\{I,X,Y,Z\}^{\otimes n}}|\langle P\rangle_\psi|^4\)
is positive, multiplicative, Clifford invariant, and one on stabilizers.
Cancelling \(Q(B)\) would give \(3/4=Q(H)=Q(v)=13/16\).
The positive-effect inequality extends the exclusion to every input.
For \(N=(\sqrt2 X+Z)/\sqrt3\) we have \(N\Gamma_3=\Gamma_3\),
\(YNY=-N\), and \(THT=e^{-i\pi/4}(I+i\sqrt3 N)/2\).
The controlled \(Y\)'s select opposite eigenstates and restore \(\Gamma_3\);
the data \(Z\) gives the signed eigenvalue ratio \(-e^{-2i\pi/3}=e^{i\pi/3}\).
\end{proof}

\end{document}